# Luminescence dosimetry in space: an overview from the first satellites to the Artemis program

Paweł Bilski

*Institute of Nuclear Physics, Polish Academy of Sciences, IFJ PAN, PL-31-342 Krakow, Poland*

**Abstract**

Luminescent dosimeters have been used for dosimetric measurements in space since the beginning of the spaceflight era. They have been and still are used in operational dosimetry, as well as in a variety of experimental studies conducted in space. This paper reviews over 65 years of these applications, covering various detector types, technical solutions, and experiments. The review begins with the first application of luminescent dosimeters in Earth’s orbit in 1960 on an unmanned Soviet satellite and extends to the Artemis I mission to the lunar orbit.

## 1. Introduction

Luminescent passive dosimeters have been used to measure cosmic ray doses since the beginning of the spaceflight era, and they are still applied for this purpose today. In the course of over sixty-five years of space research, a multitude of detector types have successfully made their way into space. The most widely used were undoubtedly thermoluminescent detectors (TLDs), but radiophotoluminescent (RPL) and optically stimulated luminescence (OSL) detectors were also applied on many occasions. The goal of this paper is to provide a comprehensive overview of the application of luminescent dosimeters in space research over the past decades of space travel.

It should be noted, that there are significant differences in the type of dosimetric data and the data availability between the early years of space exploration and more recent times. In the early years, publications were generally limited to simply providing the measured doses; in other words, they may be considered as a type of operational dosimetry reports. We can learn from them the individual radiation doses received by each astronaut, which is currently not possible as this information is regarded as personal medical data. Conversely, there were very few dosimetry-focused experimental measurements carried out in space in the 1960s, and only a small number of papers were published in scientific journals. An example of this might be the Conferences on Luminescence Dosimetry (now Solid State Dosimetry Conferences), which have been the main forum for scientists in this field since 1965. However, it was not until 1986 and the eighth conference in the series, that the first paper presenting the results of space-based measurements was presented there: Szabo et al. (1986). Most information on space dosimetry from that time may be found in the NASA reports (luckily now mostly available online) or in some review papers published many years later. Due to the limited amount of published information on dosimetry with luminescent detectors in space during that early period, this article essentially includes all available data. The situation is the opposite in the last three or four decades. While there are plenty of articles describing various research projects and experiments, very little information is available on operational dosimetry. This is probably mainly due to the aforementioned confidentiality requirement. However, technical details of the dosimetric systems used for operational dosimetry are also rarely published, perhaps because such measurements are often considered routine and not worthy of publication.

The main part of this paper is divided into three sections, corresponding to different periods of space exploration. The first one covers the initial two decades of the space era, so it extends from the launch of the first satellites to roughly the end of the Apollo missions. US and Soviet missions are discussed in separate subsections in approximately chronological order. The second section corresponds to the era of Space Shuttles and the Soviet Mir orbital station, and thus spans the years of the 1980s and 1990s. The third section begins with the launch of the International Space Station (ISS) and continues to the present day. The two latter periods are not discussed strictly chronologically, but the sections are rather divided according to subject. The main text is followed by the appendix, which contains a list of all types of luminescent detectors used in space, along with data on their earliest known applications in orbit.

## 2. Early years: 1960s and 1970s

### 2.1 Soviet flights

The first recorded application of luminescent dosimeters in space took place during the flight of an unmanned satellite, Korabl-Sputnik 2 (also named Sputnik 5 outside the Soviet Union), launched on 19 August 1960. This was a test flight of the Soviet Vostok program and the first spaceflight to send animals (dogs Belka and Strelka, as well as mice and rats) into orbit and return them safely to Earth. The dosimetry package used to measure animal doses included, in addition to film dosimeters, ‘luminescent glass dosimeters’ named ILK (name in Russian: *Individual'nyj Luminescent'nyj Kontrol*), which were covered by various filters (Janni, 1969). The term ‘luminescent glass’ may at first glance suggest that the ILK were RPL glass dosimeters, a type which was already known during that period (Schulman et al., 1951) and in the next year used in US spaceflights. However, ILK dosimeters were actually based on OSL of strontium sulphide (SrS) doped with Eu and Sm and stimulated during readout by infrared light (Antonov-Romanovsky et al., 1955). The ILK dosimeters were probably the first OSL dosimeters to be used in practice (however, the term ‘OSL’ was not yet in use at that time). The reported doses measured by ILK dosimeters during this flight ranged up to 12 mrad (0.12 mGy).

The ILK dosimeters were also used in the first manned flight of Yuriy Gagarin on 12 April 1961 (Vostok-1). The dosimeters were placed in the breast pocket in the cosmonaut's spacesuit, and the doses measured during this short 2-hour flight were up to 3 mrad (0.03 mGy).

The same research group that introduced ILK dosimeters, a few years later developed thermoluminescent dosimeters based on alumino-phosphate glass, which were named IKS (name in Russian: *Individual'nyj Kontrol Steklo*) (Bochvar et al., 1964; Bochvar, 1977). IKS dosimeters were used for the first time during the second Soviet manned spaceflight of Vostok-2 (6 August 1961). Applied together with ILK luminescent dosimeters, they measured the personal dose of cosmonaut Titov (Keirim-Markus et al., 1963). Both ILK and IKS dosimeters were used in the remaining Vostok and Voskhod missions (Volynkin et al., 1966).

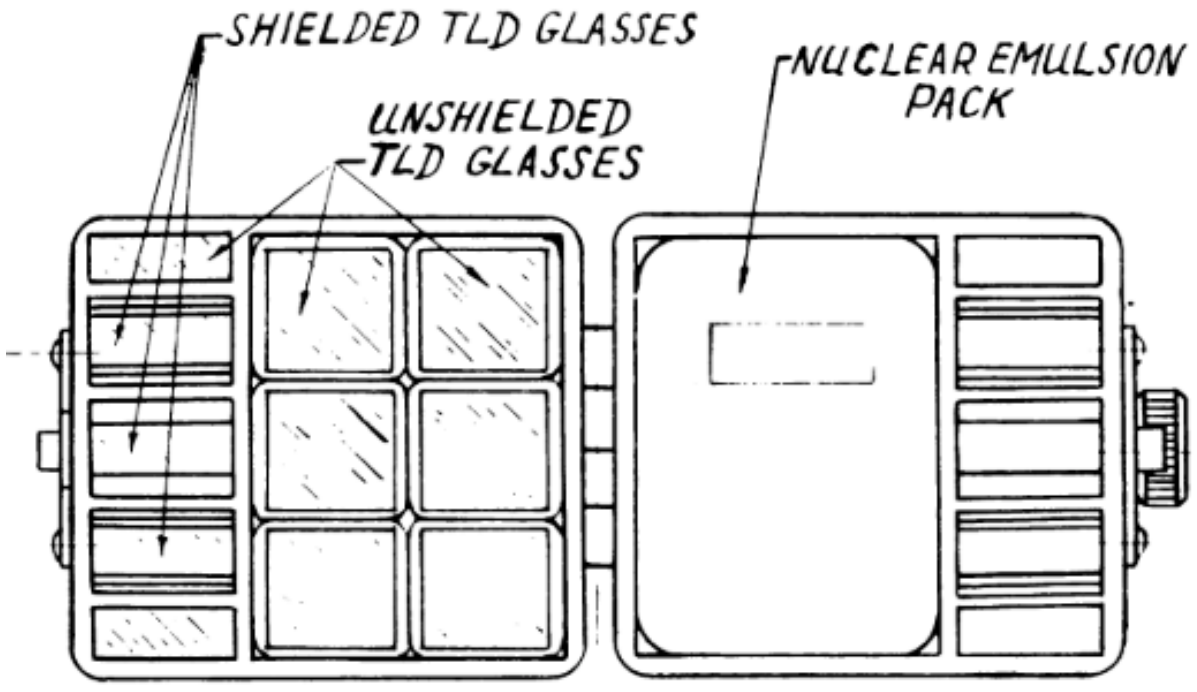

Fig. 1. Passive dosimetry package of the Soyuz program. Reproduced from (Akatov et al., 1971).

The passive dosimetry used in the early flights of the Soyuz spacecrafts (years 1968-1970, Soyuz-3 to -9) was described in detail by Akatov et al. (1971). ILK dosimeters had apparently stopped being applied by that time, and the measurements were based on thermoluminescent glass dosimeters (they are not named IKS in that paper, but it is clear that these are the same type of TLDs). The paper by Akatov et al. (1971) also reveals the composition of the glass dosimeters: $P_2O_5$ (80% by weight), $Al_2O_3$ (9.5%), MgO (10.5%) and $Mn_3O_4$ as a dopant. Each passive dosimetry package used in the Soyuz programme contained six unshielded TLD square plates with the dimensions 13x13x4 $mm^3$ and five TLD cylinders (diam. 5 mm, length 15 mm), some of which were shielded by different metal filters (see Fig. 1). Each cosmonaut used three packages: at the chest, at the right side of the torso and on the right thigh. The declared detection threshold of the TLD system was 5 mrad (0.05 mGy). Alumino-phosphate glass dosimeters were then used for space measurements until at least the mid-1990s (Petrov, 1997, 2002). They were also widely applied in the Soviet Union for various other radiation dosimetry applications (Bochvar and Keirim-Markus, 1993).

In 1977, Salyut-6 was launched, which was the first orbital space station prepared for long-term human habitation. In 1979, an international experiment comparing the response of various passive detectors was carried out on the Salyut-6, which was probably the first project of that kind (Akatov et al., 1981). It included participation of scientists from Hungary (powders of $CaSO_4$:Dy, $CaSO_4$:Tm,$^7LiF$), Bulgaria ($^7LiF$ and $^6LiF$ crystals), East Germany ($CaF_2$), and Soviet Union (TL alumino-phosphate glass). For $CaSO_4$ this was the first reported use in space.

## 2.2 US flights

The first reported US application of luminescent dosimeters in space took place during flights of recoverable satellites (Attix et al., 1963). While these measurements are quite well described, no information is available about the exact dates, as details identifying satellite flights were considered as classified. The author revealed only that there were six flights “during the latter part of 1961”. It is worth noting that this vaguely defined period coincides with the date of the Vostok-2 flight, which is described above as being the first instance of TLDs being used in space. Without knowing the exact dates, it is therefore uncertain which flight was actually the first.

The dosimeters consisted of $CaF_2$:Mn, whose thermoluminescent properties were described a few years earlier (Ginther and Kirk, 1957). The material in powder form was contained in glass tubing with a diameter of 1 mm and length of 13 mm. The measured doses ranged up to 200 mrad (2 mGy). Silver-activated phosphate glass rod dosimeters were also used during these flights (undoubtedly RPL dosimeters, but no further information was provided), but the doses were below the detection limit of this system.

Luminescent dosimeters were not used in the first US manned flights. This did not happen until the Mercury-Atlas 8 mission in October 1962 (Warren and Gill, 1964). On that mission, astronaut Walter Schirra was equipped with five dosimeters located in his suit and helmet (Fig. 2a). The dosimeters consisted of 1-inch-long 1/8-inch-diameter polyethylene tubes containing lithium fluoride thermoluminescent powder (Richmond, 1969, 1972). While there is no information about the type of LiF material, we may well assume that it was LiF:Mg,Ti. The dose threshold of the TL system at that time was as high as 30 mrad (0.3 mGy) and was not exceeded on this mission.

By the time of the Gemini program, significant improvements had been made to the thermoluminescent dosimetry system, effectively lowering the measurement threshold to around 10 mrad (0.1 mGy). Crew dosimetry was still based on LiF:Mg,Ti powder contained in tubes (Fig.

2b). Each astronaut was equipped with four passive dosimeters, two of which were located on the left and right of the chest, and two on the thigh and helmet (Richmond, 1994). The measured doses varied from 10 mrad (0.1 mGy) (Gemini VIII) to over 700 mrad (7 mGy) (Gemini X) (Richmond, 1972).

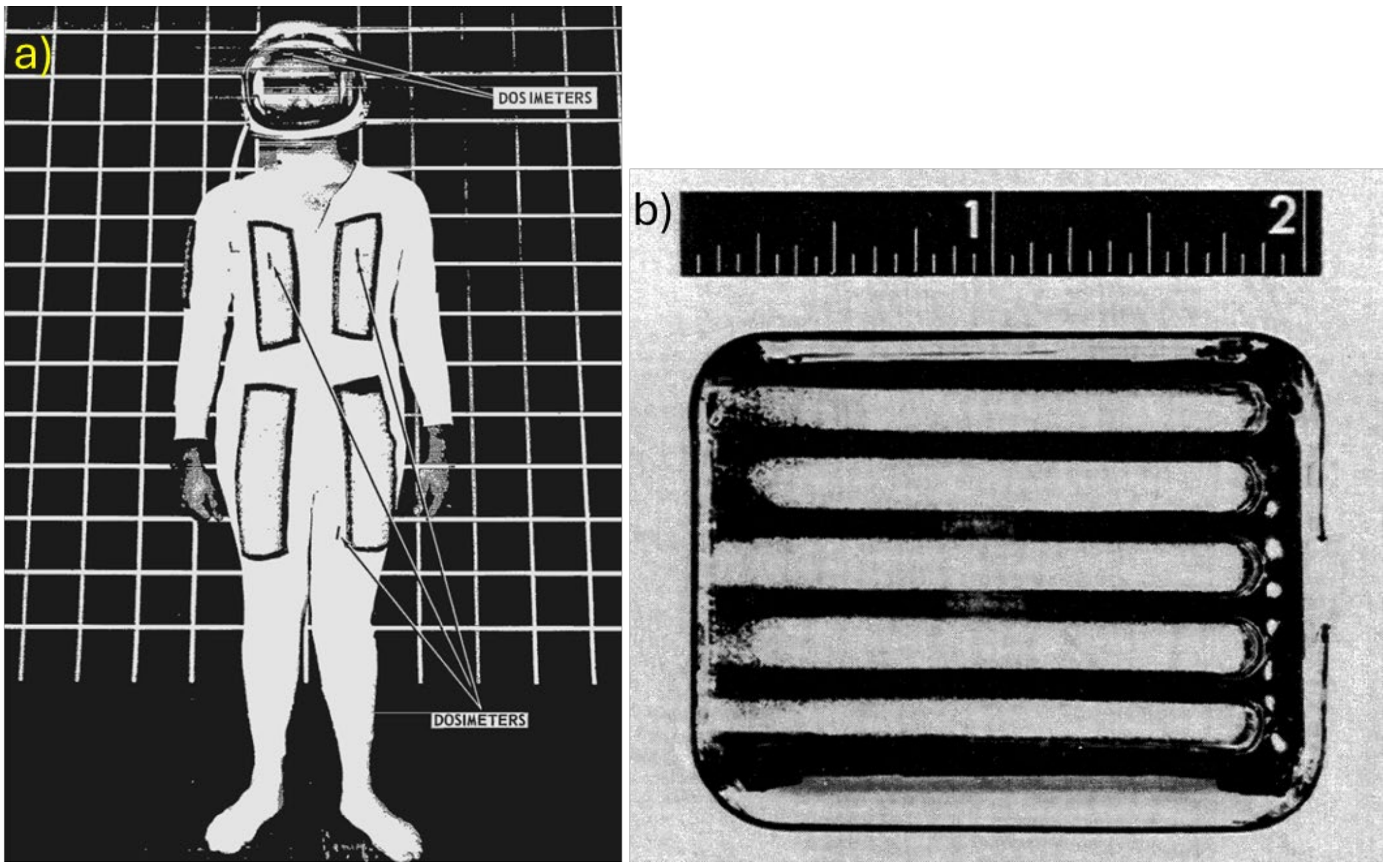

Fig. 2. The early NASA TL dosimetry. a) Placement of TLDs on the Mercury-Atlas 8 pilot Walter Schirra. Reproduced from (Warren and Gill, 1964); b) Gemini passive dosimetry package. Reproduced from (Richmond, 1972).

During the Gemini IV and VI-A missions in 1965, an experiment called D-08 was carried out, which can probably be regarded as a precursor to many types of measurements performed in space in later years. It was the first intentional comparison of the responses of various passive detectors in space, the first mapping of dose distribution in a spacecraft, and the first use of $^{6}LiF/^{7}LiF$ pairs to measure neutrons in orbit (exploiting the high cross section of $^{6}Li$ for thermal neutron capture). The passive packages included several TLDs and RPL glasses, as well as nuclear emulsions, activation foils and pocket ionization chambers (Richmond, 1994; Schneider et al., 1966; Stovall et al., 1968). The variety of TLDs consisted of $^{6}LiF$:Mg,Ti, $^{7}LiF$:Mg,Ti and $CaF_2$ (no information on the dopant, but it may be assumed to be Mn). LiF TLDs were the same as those used for crew dosimetry. $CaF_2$ powder was coated on a heating element which was sealed within a vacuum container (bulb-type dosimeter). Two types of silver-activated phosphate glass RPLs were used: "glass needle system" (produced by Bausch and Lomb Inc) and the "Toshiba glass” system. The glass needles were 1 mm in diameter and 6 mm in length and there were capable only for measurements of high doses, having a sensitivity threshold of 1 rad (0.01 Gy). The Toshiba detectors had the form of rectangular glass blocks 6x6x3 $mm^3$. The comparison of the obtained results is presented in Figure 3.

a) b)

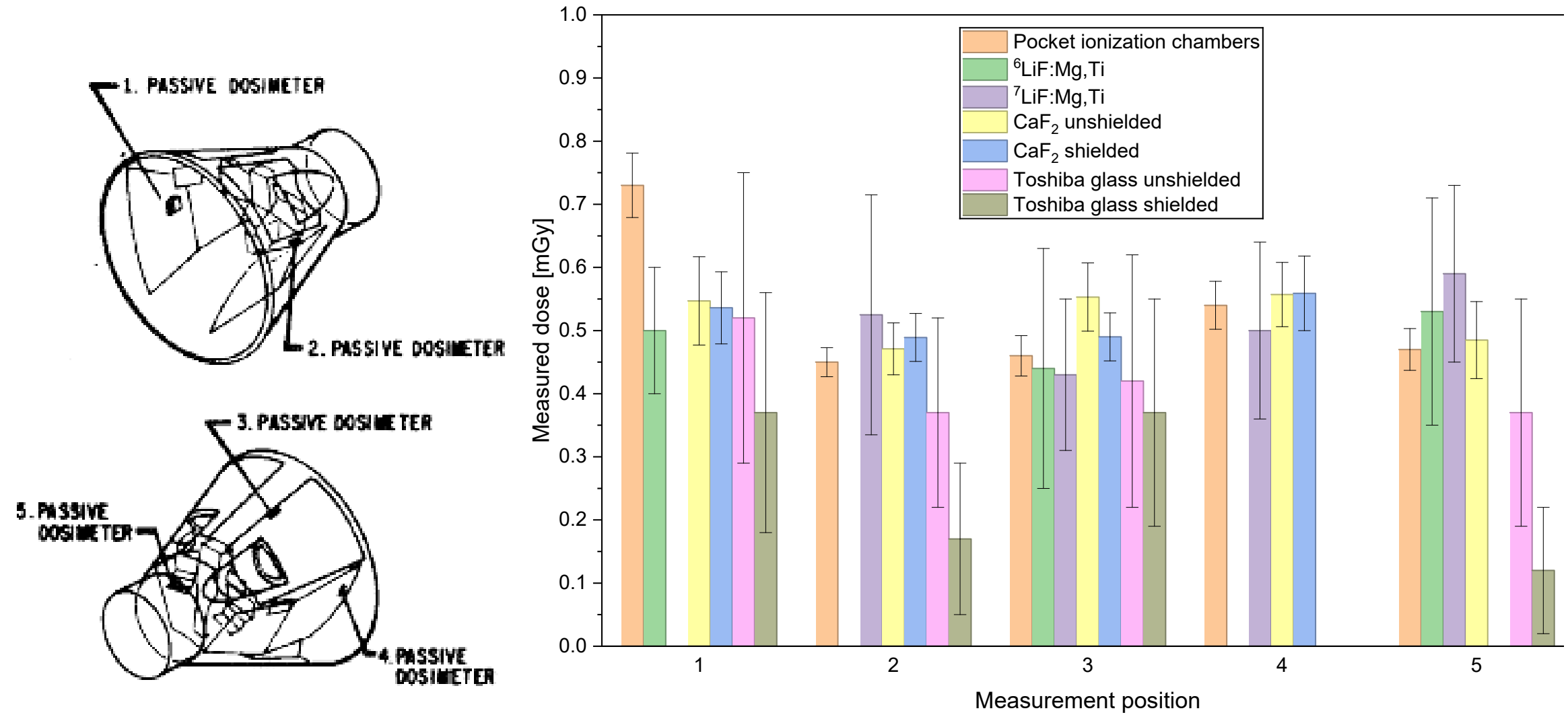

Fig. 3. Experiment D-08 on Gemini IV mission: a) distribution of passive dosimeters inside the spacecraft (reproduced from (Stovall et al., 1968)), b) comparison of doses measured with different dosimeter systems; plot based on the data from (Stovall et al., 1968).

For the Apollo program, several new active radiation measurement systems were developed, but TLD dosimeters remained essentially unchanged from those used in the Gemini program (Richmond et al., 1968; Richmond and Hardy, 1994). Each astronaut wore four passive dosimetric packages (one on the right chest, left thigh, right ankle, and helmet).

At the Skylab space station (1973-74) several passive integrating dosimeters were located for dose mapping. Among various passive detector systems, TLDs were also used: $^{6}$LiF, $^{7}$LiF and $CaF_2$ (Ainsworth et al., 1976; Schneider et al., 1972) (there is again no information on the dopants).

In the last two Apollo missions to the Moon – Apollo 16 and 17 – a biological experiment called Biostack was flown. It consisted of a stack of monolayers of biological material, each of which was sandwiched between several different types of passive detectors (Bücker et al., 1973a; Bücker et al., 1973b). Among them, LiF TLDs of unspecified type were used.

## 3. Era of Space Shuttles and Mir station: 1980s and 1990s

### 3.1 Operational dosimetry

For the US Space Shuttle (STS) program (the first flight, STS-1, of the Columbia shuttle was in April 1981), new passive dosimeters were developed. They consisted of Lexan holders with a number of wells to accommodate the standard commercial TLD chips (plus track detectors or activation foils). It was, therefore, a departure from using TLDs in powder form, as for the Gemini and Apollo missions. The configuration of TLDs varied over the years, but typically four types were used: $^{6}$LiF:Mg,Ti (TLD-600), $^{7}$LiF:Mg,Ti (TLD-700), $^{nat}$LiF:Mg,Ti (TLD-100) and $CaF_2$. It seems that at the beginning $CaF_2$:Mn was used (Richmond and Hardy, 1994), while after 2000 $CaF_2$:Tm (TLD-300) was introduced (Gaza et al., 2007; Schimmerling, 2009). The advantage of the latter was in the described by Hoffmann and Möller (1980) capability to obtain information on radiation LET from the high-temperature peaks (see also section 3.3.4).

Very similar dosimeters of the described construction were used both as the Crew Passive Dosimeters (CPD) measuring personal doses and Passive Radiation Detectors (PRD) for area dosimetry. The CPDs were worn on the arm while inside the vehicle, and on the side of the torso during extravehicular activities (EVAs). PRDs were flown attached to permanently specified locations inside the Shuttle crew compartment. In spite of the variety of the used TLDs, the crew dosimetry after STS-6 was simplified by using TLD-100 as the basis for low-LET radiation measurement (Richmond and Hardy, 1994).

Soviet, and later Russian, operational dosimetry on board Soyuz spacecraft, as well as MIR and Salyut space stations, was based on alumino-phosphate TL glass dosimeters until at least 1997 (Petrov, 1997, 2002). Until 1982, each crew member wore three dosimeters marked ID-3. Later, only one dosimeter of somewhat changed construction (marked ID-3M) was used (Petrov, 2002). There is no publication specifying what type of TLDs were used for operational dosimetry in Russia after 1997. The last publication mentioning the use of Russian TL glass in space research concerns STS-60 flight in 1994 (Badhwar et al., 1996), when an experiment aimed at comparison of US and Russian dosimetry systems was carried out. The Russian scientists used there three types of TLDs: glass dosimeters (TLS-2), LiF:Mg,Ti (DTG-4) and $Al_2O_3$ (TLD-500K). In several later publications, the use of LiF:Mg,Ti TLDs in Russian experiments in space is reported (Inozemtsev et al., 2015; Kodaira et al., 2014; Shurshakov et al., 2004). It is possible that LiF:Mg,Ti TLDs were also introduced into operational dosimetry, but there is no confirmation of this fact.

## 3.2 Phantom experiments

The greater transport capabilities of Space Shuttles made it feasible to carry out in-orbit phantom measurements, which are necessary for evaluating organ doses. The first of such experiments consisted of the exposure of the Alderson Rando™ phantom head, fully equipped with TLDs, on board the Space Shuttle in August 1989 (STS-28) (Konradi et al., 1992). The experiment was then repeated in February 1990 (STS-36) and April 1990 (STS-31). The duration of these flights was around five days. The orbits of these missions were complementary, resulting in different proportions between contributions of the galactic cosmic rays and inner belt protons to the total dose. The paper does not specify the type of TLDs used, but they were presumably LiF:Mg,Ti detectors, typically used by NASA.

The next phantom experiment was conducted in June 1998 as a collaboration between NASA and the National Space Development Agency of Japan (NASDA) (Badhwar et al., 2002; Yasuda et al., 2000; Yasuda and Fujitaka, 2002). For this experiment, a full-size phantom torso named 'Fred', equipped with active and passive detectors, was launched on the ninth Shuttle-Mir mission (STS-91, duration 9.8 days). The project aimed to relate skin doses to organ doses. NASA used LiF:Mg,Ti (TLD-100) chips, which were distributed in 358 holes (four pieces per each) made in 32 slices of the phantom. Additionally, TLD-700/TLD-600 pairs were located in a few positions in the phantom. NASDA provided 57 dosimeter packages, each containing several types of TLDs: $Mg_2SiO_4$:Tb (MSO), BeO:Na, $Al_2O_3$, $^{6}Li/^{7}LiF$, $CaF_2$:Mn, as well as FD-7 RPL glass dosimeters. Only the data for MSO and RPL glass were published (Yasuda et al., 2000; Yasuda and Fujitaka, 2002). FD-7 RPL dosimeters measured systematically lower doses than MSO TLDs. MSO detectors were developed in Japan (Doke et al., 1995) and are presently used for operational dosimetry in the Japanese module of the ISS (see section 4.1).

Between 1997 and 1999, a spherical, water-filled phantom with a diameter of 35 cm and special channels to accommodate TLDs, was flown on board the Mir space station (Berger et al., 2004). The phantom was equipped with $^{7}LiF$:Mg,Ti and $^{6}LiF$:Mg,Ti detectors, which were operated by the Technical University of Vienna. The experiment comprised three phases, with exposure times ranging from 99 to 271 days — much longer than previous phantom experiments. The TLDs were positioned at different depths within the phantom to allow depth–dose distributions to be determined.

## 3.3 Special instruments and methods

### 3.3.1 Pille

At the end of the 1970s, a TLD system named Pille was developed in Hungary, designed for performing measurements directly in orbit. It was applied for the first time on board the Salyut-6 station in 1980 (Fehér et al., 1981). The system consists of bulb dosimeters and a small, compact TL reader (see Fig. 6a). The first version utilized $CaSO_4$:Tm material, which in 1983 was replaced by $CaSO_4$:Dy. Versions with $^{6}$LiF:Mg,Ti and $^{7}$LiF:Mg,Ti were also prepared. Pille turned out to be a very successful construction and was then used at Mir station, the space shuttle, and after several upgrades, it is still being used on the ISS (see section 4.1) (Apáthy et al., 2002; Deme et al., 2005; Pinczés et al., 2024).

### 3.3.2 Proton spectrometer

In the mid-1980s, a passive proton spectrometer was developed by NASA and flown on several Space Shuttle missions (Richmond et al., 1987). This consisted of a set of five spheres made of different materials, each containing TLDs. The combination of different densities and sizes of spheres resulted in an effective thickness range of 0.0001 $g/cm^2$ (gelatin sphere) to 17 $g/cm^2$ (brass sphere). Five pieces of LiF:Mg,Ti (TLD-100) were used as detectors in each sphere. The results of these measurements were quite positive, as they indeed allowed the unfolding of the proton spectrum. However, it appears that the concept of the proton spectrometer based on TLDs has been discontinued – there is no record in the literature of any further implementation of this method.

### 3.3.3 Combined TLD+NTD measurements

In 1995, Doke et al. (1995), proposed a method for combining the results of TLD measurements with those provided by nuclear track detectors (NTDs). The measuring ranges of TLDs and NTDs are almost complementary. CR-39, the most commonly used type of NTD, has a detection threshold of approximately 10 keV/μm; consequently, radiation with a lower LET is not registered. Conversely, TLDs usually demonstrate an efficiency close to unity up to approximately 10 keV/μm. For higher LET, efficiency decreases, but does not drop to zero. If we know the approximate dependence of TL efficiency on LET, the low-LET dose can be calculated:

$$D_{Lo} = D_{TLD} - \sum_{i} \eta(L_i) D_{NTD}(L_i) \Delta L_i$$

where $D_{Lo}$ is the dose for LET<10 keV/μm, $D_{TLD}$ is the dose measured by a TL detector, $L_i$ is a value of LET, $D_{NTD}$ is the dose measured by a track detector, and $\eta$ is the relative TL efficiency for $L_i$. From that, it is possible to calculate total dose equivalent and quality factor. This method became the standard approach to passive dosimetry in space and is still commonly used today (Ambrožová et al., 2016; Benton and Benton, 2001; Hajek et al., 2008; Zhou et al., 2007). It was also recommended for operational dosimetry of US astronauts (NCRP, 2002).

### 3.3.4 LET estimation with TLDs

At the beginning of the 1990s, Vana and coworkers developed a method for extracting information about radiation LET from the thermoluminescent glow curve of LiF:Mg,Ti and applied it to the data acquired in various space missions (Vana et al., 1992; Vana et al., 1996). It is based on the different responses of the main TL peak and the high-temperature peaks to LET. Earlier, a similar approach was proposed also for $CaF_2$:Tm (Hoffmann and Möller, 1980). Vana and coworkers defined an HTR parameter (high-temperature ratio), which allowed quantification of the TL-LET relationship. The HTR method was used in several measurements in space (Berger et al., 2004; Hajek et al., 2006; Schöner et al., 1999; Yasuda, 2001). Another variant of TLD-based LET estimation was by using the ratio of signals of different types of TLDs, namely LiF:Mg,Ti and LiF:Mg,Cu,P (Bilski, 2006). This ratio was also proposed for the estimation of a local shielding thickness on board a spacecraft (Bilski et al., 2016). The HTR method was later criticized (Horowitz et al., 2003), and it was demonstrated that in a general case of an unknown mixed radiation, the HTR method may produce erroneous values of an average LET (Bilski, 2010). However, HTR is useful as a good qualitative indicator of the increased ionization density, and it may also be successfully used for correcting a decreased TL efficiency for high-LET radiation.

## 3.4 Other experiments and measurements

In the 1980s, TLDs became frequently used for measuring doses in life sciences experiments involving the exposure of various samples to space conditions. TLDs were perfectly suited to this application thanks to their small dimensions, which meant they could be located exactly in the position of the biological samples and without disturbing the surrounding area. Among such experiments one should mention the Biostack (unspecified LiF detectors) and Biorack ($^{6}$LiF:Mg,Ti and $^{7}$LiF:Mg,Ti pairs) experiments, carried out on the Space Shuttle (Beaujean et al., 1999; Bücker et al., 1984; Reitz et al., 1986).

Another group of measurements was performed on unmanned satellites. They were partly also related to biological experiments, and partly aimed at measurements of depth-dose distribution of weakly penetrating radiation. For the latter purpose, the containers with the experimental setup were often mounted on the outer surface of satellites and opened once in orbit. In 1983, Szabo et al. (1986) used rods of $CaSO_4$:Dy with PTFE on the Cosmos-1451 satellite. The exposed rods were then cut into ultra-thin discs with a thickness of 25 µm to 100 µm, and the TL signal was measured for each disc separately. Over the years 1984-1987, Akatov and coworkers (Akatov et al., 1989) measured the depth-dose distributions on a series of subsequent Cosmos satellite flights using two types of aluminophosphate glass TLDs: Soviet and Czechoslovak (Spurny, 1990). The highest dose rate was measured on the Cosmos-1751 satellite: 9.3 Gy/day within the first 100 µm. Schmidt et al. (1990) used $CaF_2$:Mn with PTFE on the Cosmos-1887 satellite (also known as Bion/Biocosmos-8) and measured doses much exceeding 10 Gy in 50 µm thick disks after a 13-day flight. This type of detector was also used in measurements outside the Mir space station (Schmidt et al., 1994). Spurný and Votočková (1992) used on the Cosmos-2044 (Bion/Biocosmos-9) satellite $CaSO_4$:Dy mixed with PTFE and silicone rubber, as well as Czechoslovak aluminophosphate glass TLDs. Reitz used LiF:Mg,Ti detectors of all isotopic versions (TLD-100/-700/-600) for measurements carried out both inside (doses to biological samples) and outside (depth-dose distributions) the Bion-8 and Bion-9 satellites (Reitz et al., 1990; Reitz et al., 1992). These and several other measurements with TLDs in open space were summarized in (Reitz et al., 2002). This publication also reports data from the Biopan-3/Foton-12 experiment, in which, besides standard LiF:Mg,Ti TLDs, thin-layer $^{nat}$LiF:Mg,Ti (MTS-Ns) detectors (Bilski et al., 2002), manufactured in a two-layer technique (Budzanowski et al., 1993), were also used.

In another publication, Reitz (2001) summarized the results of numerous neutron measurements carried out with $^{6}$LiF:Mg,Ti/$^{7}$LiF:Mg,Ti pairs on space shuttles, the Mir station, and satellites between 1985 and 1997. The measured neutron signal, based on the difference between $^{6}LiF$ and $^{7}LiF$ readings, varied between 1 µGy/day and 32 µGy/day. The given neutron signals, expressed in terms of dose rate, are based on gamma-ray calibration only and do not represent actual absorbed doses. Reitz attempted to estimate the corresponding neutron fluxes and arrived at values ranging from 0.2 $cm^{-2}s^{-1}$ to 2.4 $cm^{-2}s^{-1}$.

In the 1980s, China also was realizing a program of launching recoverable satellites, and thermoluminescent detectors were used on some of them. The list of the applied detector types includes LiF:Mg,Ti, $CaSO_4$:Tm and LiF:Mg,Cu,P (Zhong-lun et al., 1993). The use of the latter material is remarkable, as it was the first application of high-sensitive LiF:Mg,Cu,P in space.

## 4. Era of ISS: $21^{st}$ century

### 4.1 Crew and area dosimetry

The launch of the International Space Station (ISS) (November 2000: Expedition 1 – the first crew to reside on board the ISS) opened a new era in dosimetric measurements in space. It triggered broader and more intensive international collaboration between research groups and provided more opportunities to conduct experiments in orbit. Just at the beginning of 2001, two experiments were started aimed at mapping the dose distribution in the ISS modules: DOSMAP in the US Lab and BRADOS in the Russian segment. DOSMAP was an international collaboration of several research groups (Reitz et al., 2005). TLDs were provided by DLR Cologne and IFJ Kraków and included LiF:MgTi (with $^{7}Li$ and $^{6}Li$) and LiF:Mg,Cu,P (with $^{nat}Li$, $^{7}Li$ and $^{6}Li$). The Hungarian group provided several Pille bulbs with $CaSO_4$:Dy. BRADOS was a collaboration between IBMP Moscow and the Technical University in Vienna (Hajek et al., 2006). The Austrian group provided a set of $^{7}LiF$:Mg,Ti, $^{6}LiF$:Mg,Ti, $^{7}LiF$:Mg,Cu,P, $CaF_2$:Tm, $CaF_2$:Dy TLDs (Berger, 2003; Berger et al., 2004). BRADOS was continued in the following years and also included participants from Japan and the USA with RPL glass dosimeters and OSL $Al_2O_3$:C (Yasuda et al., 2005).

US crew dosimetry on ISS was performed with passive dosimeters, similar to those used on STS. They contained LiF:Mg,Ti (TLD-100/-700/-600) and $CaF_2$:Tm (TLD-300) TLDs, as well as CR-39 track detectors. Since 2005, $Al_2O_3$:C (Luxel type) OSLDs were added to the sets (Semones et al., 2005). Area dosimetry was performed with similar detector sets, called Radiation Area Monitors (RAM), distributed typically in 18 locations across the ISS (Gaza et al., 2007). In 2020, passive dosimeters were replaced with Crew Active Dosimeters (Gaza et al., 2024).

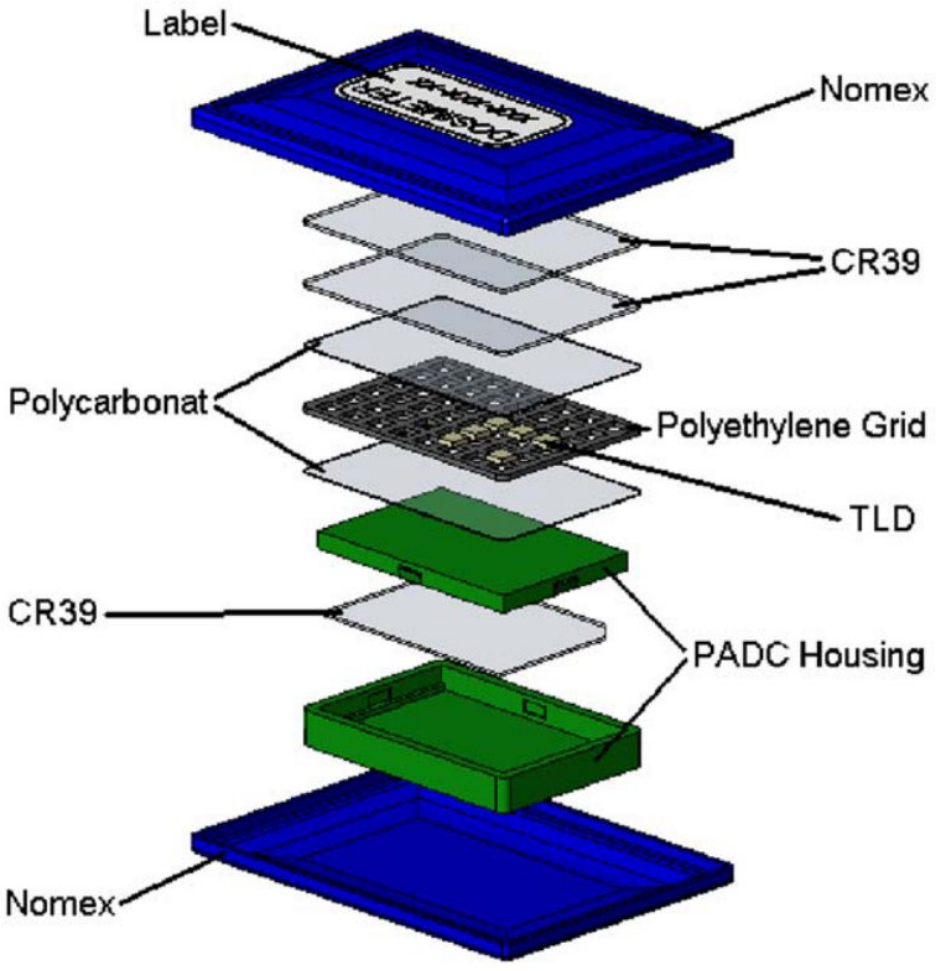

Fig. 4. Exploded view of the internal detector configuration of a EuCPD. Reproduced from (Straube et al., 2010).

European Space Agency (ESA) and the Japan Aerospace Exploration Agency (JAXA), both very active in ISS utilization, developed their own passive dosimetry systems. The European Crew Personal Dosimeter (EuCPD) was described by Straube et al. (2010). Similarly to other dosimeters, it contains $^7$LiF:Mg,Ti/$^6$LiF:Mg,Ti TLDs, and plastic nuclear track detectors. Figure 4 shows an exploded view of the internal detector configuration of a EuCPD. Initially, European astronauts used two EuPCDs, one worn on the torso and one on the ankle. Later, this was reduced to a torso dosimeter. Separate dosimeters are used for extravehicular activity (EVA). Figure 5 shows an external view of the crew's personal dosimeters used on the ISS: Russian, American and European (ESA). The marking on the Russian dosimeter (ID-3M) suggests that it is the same type of dosimeter as applied on the Mir station (see section 3.1); however, as was discussed, it is not known what type of TLD detector was used inside the Russian dosimeters after 1997.

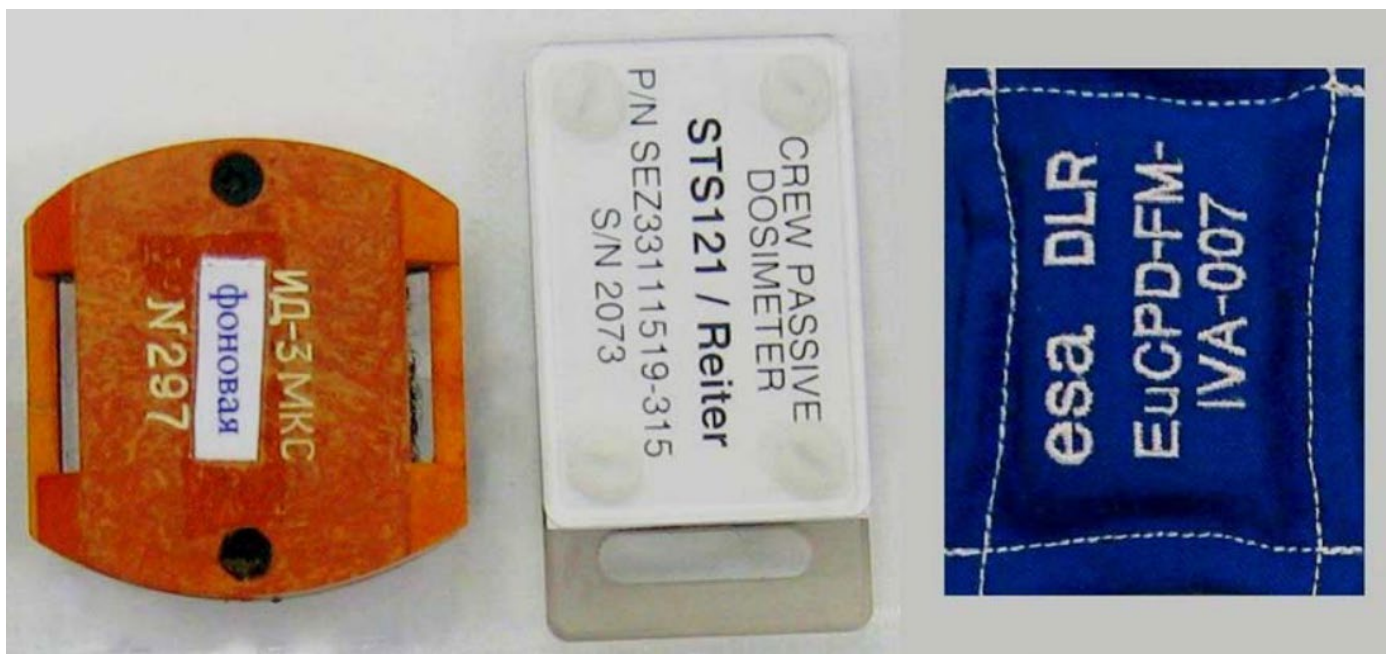

Fig. 5. A comparison of the external view of the crew's personal dosimeters used at the ISS. From left to right: Russian, American and European (ESA). Reproduced from (Straube et al., 2010).

The Pille TLD system (see section 3.3.1), consisting of bulb dosimeters and a compact reader, has been operating continuously on board the ISS since 2003 (Apáthy et al., 2007). The reader is installed in the Russian Zvezda module, while several dosimeters are located in different areas of Zvezda. Pille are also used for personal dosimetry during spacewalks (EVAs) – see Figure 6 (Hirn et al., 2024; Pinczés et al., 2025). One dosimeter is permanently inserted in the reader for automatic cyclic measurements, typically every 90 minutes. This makes the Pille a unique semi-active TL system. It has recently been demonstrated that periods as short as 15 minutes are sufficient for measuring doses with acceptable uncertainty (Pinczés et al., 2024). This means that Pille can distinguish between doses measured when crossing the region of increased radiation (the South Atlantic Anomaly, SAA) and the remainder of cosmic radiation – see Figure 7.

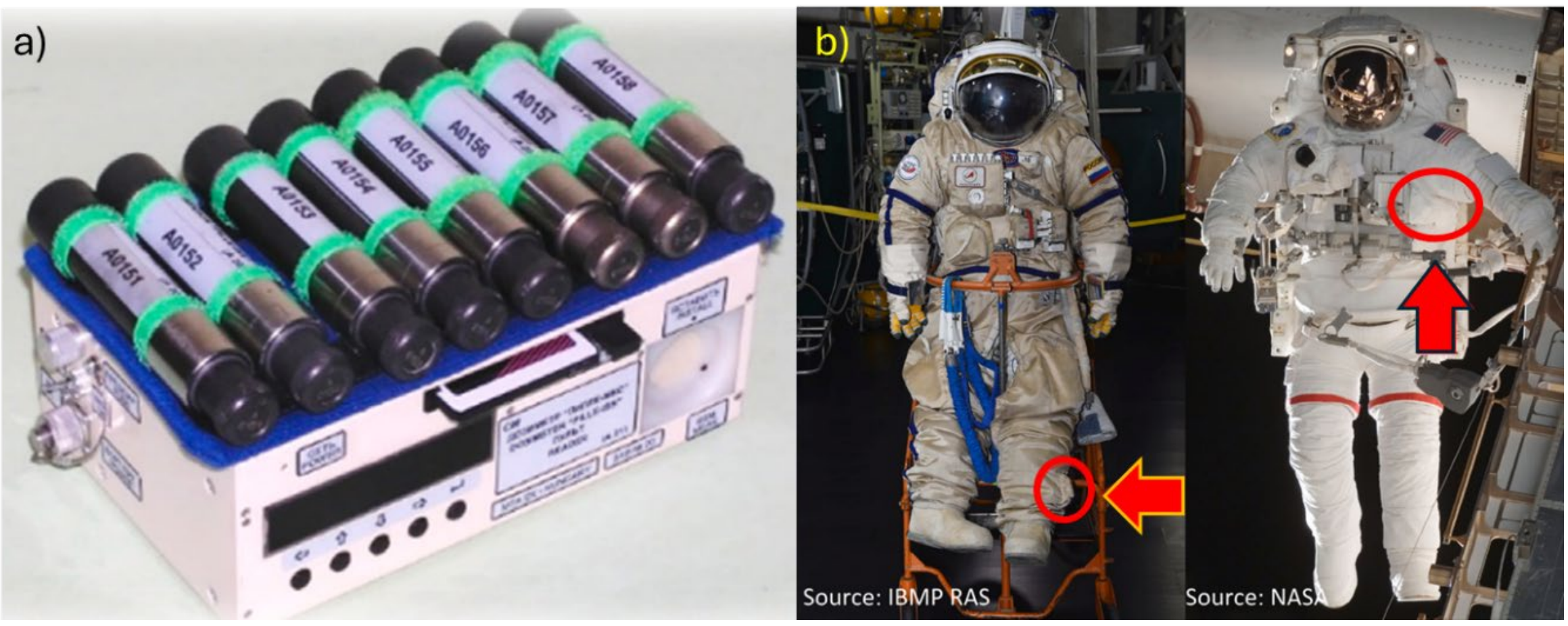

Fig. 6. The Pille TLD system: a) the dosimeters on top of the reader; b) the locations of the Pille dosimeters in the spacesuits (marked with an arrow and circle): left – Russian Orlan-M, right – US EMU. Reproduced from (Pinczés et al., 2024; Pinczés et al., 2025)

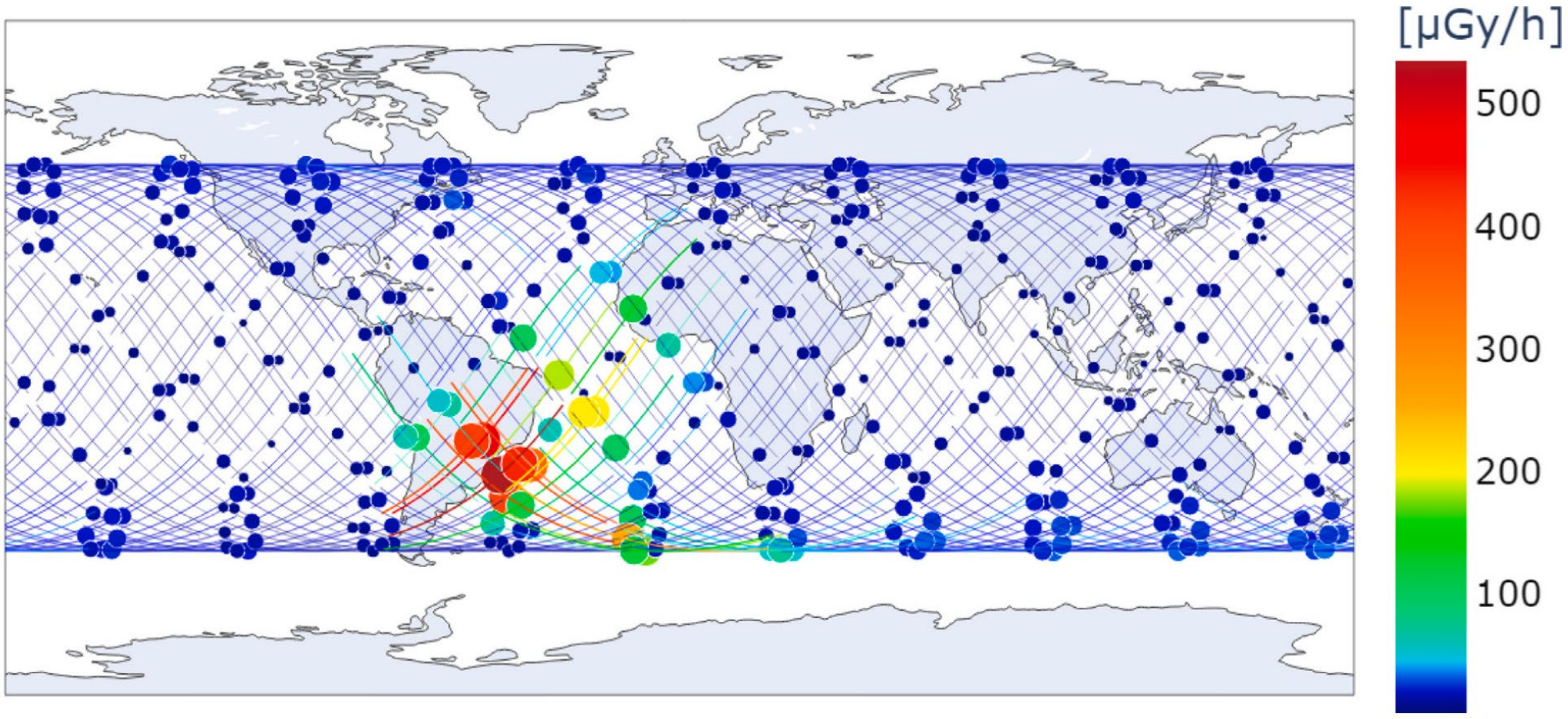

Fig. 7. The dose rates from the 15 min measurements with Pille shown on a world map. The size and color correspond to the dose rates. Each circle is accompanied by a line, representing a 15 min orbital segment. The highest dose rate is 536 μGy/h. Reproduced from (Pinczés et al., 2024).

A dosimetric package called PADLES (Passive Dosimetry for Life Sciences) was developed for dosimetry of Japanese astronauts and other measurements performed in the Japanese Experiment Module *Kibō* (Nagamatsu et al., 2013a; Tawara et al., 2011). This package includes $Mg_2SiO_4$:Tb (MSO) TLDs and track detectors. The $Mg_2SiO_4$:Tb is in powder form and is encapsulated with argon gas in thin-walled Pyrex glass tubes (Fig. 8). This therefore marks a return to the method used in the early 1960s, during the US Mercury and Gemini programs.

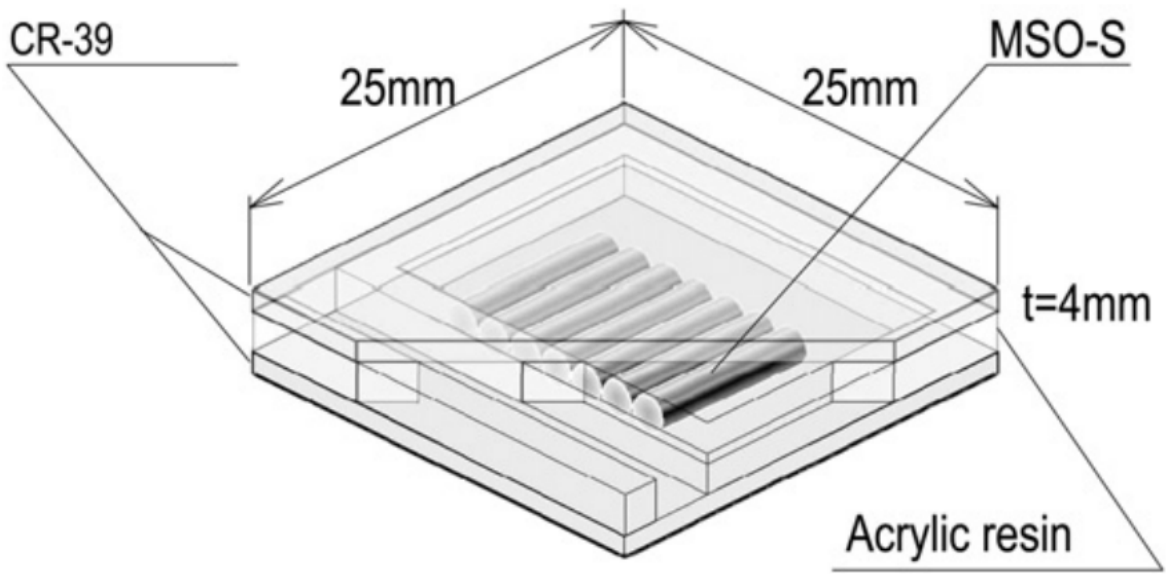

Fig. 8. Construction of the PADLES dosimeter. Reproduced from (Tawara et al., 2011).

In years 2009-2010, an ESA project named DOSIS was conducted, aimed at mapping dose distribution inside the European Columbus module of the ISS. Since 2012, the project has continued as DOSIS-3D and is still ongoing as of the end of 2026 (Berger et al., 2016). Within this project, Passive Detector Packages (PDP), containing a variety of TLDs, OSLDs and track detectors, are located at 11 fixed positions inside Columbus for about 6-month exposure periods. DOSIS-3D is a large international collaboration and each participating group provides their own detector sets. The detectors used included: $^{7}LiF$:Mg,Ti, $^{6}LiF$:Mg,Ti, $^{nat}LiF$:Mg,Ti, $^{7}LiF$:Mg,Cu,P, $^{6}LiF$:Mg,Cu,P, $CaF_2$:Tm, $CaSO_4$:Dy, $Al_2O_3$:C (both as OSL and TL), BeO (OSL). In recent years, LiF fluorescent nuclear track detectors have been also applied in PDPs (see section 4.5).

## 4.2 Phantom measurements

In 2004, the project called MATROSHKA started, which was the biggest application of TLDs in space research ever carried out (Berger et al., 2013; Reitz et al., 2009). It consisted of exposure on the ISS of a human phantom equipped with a huge number of detectors, mostly TLDs. There were four phases of the experiment (MTR-1, MTR-2A, MTR-2B, and MTR-Kibō), lasting about 1–1.5 years each, with the phantom located in various modules of the ISS. During the first phase (MTR-1), the phantom was mounted outside the Zvezda module for a period of 1.5 years.

The phantom used was an Alderson Rando upper torso with head, sliced into 33 2.54 cm-thick sections. To enable precise dose mapping across the torso of the phantom, channels were created to accommodate approximately 5800 TLDs, which were positioned at regular intervals in 354 polyethylene tubes. Further luminescent and track detectors were placed in polyethylene boxes at the positions of selected organs (the eye, lung, stomach, kidney and intestine), as well as in the 'poncho' covering the phantom. TLDs and OSLDs were provided by DLR Cologne, TU Vienna, IFJ Kraków, OSU Stillwater, NIRS Chiba, IBMP Moscow, JAXA and NASA. The main part of the measurements was based on $^{7}$LiF:Mg,Ti/$^{6}$LiF:Mg,Ti TLDs (operated by IFJ, DLR and TU), but the list of the used detectors included: $^{nat}$LiF:Mg,Ti, $^{7}$LiF:Mg,Cu,P, $^{6}$LiF:Mg,Cu,P, $CaF_2$:Tm, $Mg_2SiO_4$:Tb (MSO), $Al_2O_3$:C (Luxel OSL), as well as a special version of $^{7}$LiF:Mg,Ti (MTT-7) with increased high-LET efficiency (Bilski et al., 2004). The obtained results enabled determination of the dose distribution inside the phantom (see Fig. 9), organ doses and finally effective doses. An interesting finding was that in an extravehicular exposure, due to a very steep dose gradient from the skin to the inner organs, the measurements of a personal dosimeter may overestimate an astronaut's effective dose by a factor of more than three (Puchalska et al., 2014).

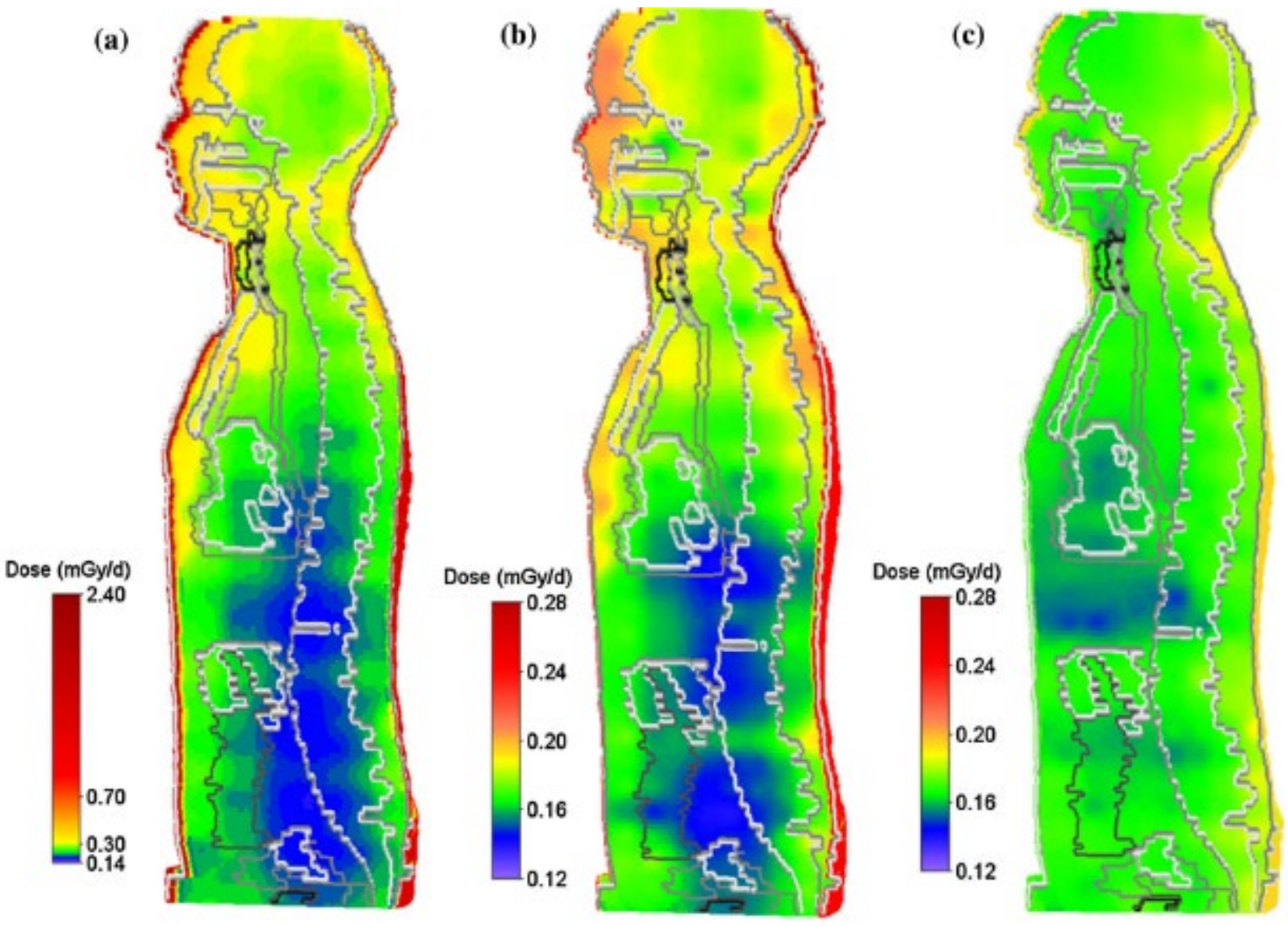

Fig. 9. Continuous dose distributions measured with $^{7}$LiF:Mg,Ti TLDs for (a) MTR-1, (b) MTR-2A and (c) MTR-2B phases of the MATROSHKA experiment (note different color scales). Reproduced from (Puchalska et al., 2014).

In parallel with the MATROSHKA project, the Institute of Biomedical Problems (IBMP) in Moscow carried out another phantom experiment, named MATROSHKA-R (Shurshakov et al., 2004). The phantom used in the experiment was a 35 cm sphere made of tissue-equivalent plastic, equipped with 20 rod-shaped containers for TLDs, enabling the placement of TLDs at various depths within the sphere. Several measurement sessions were conducted with the phantom located in different ISS compartments. LiF:Mg,Ti TLDs were mainly used, along with $CaSO_4$:Dy (Jadrníčková et al., 2010) and $Mg_2SiO_4$:Tb (Nagamatsu et al., 2013b).

The most recent of the phantom experiments in space was performed not on the ISS, but on the lunar orbit. In 2022, the Matroshka AstroRad Radiation Experiment (MARE) was flown as part of the NASA Artemis I mission to the Moon orbit (Berger, 2023). It consisted of the exposure of two female phantoms, named Helga and Zohar, each equipped with various detector systems provided by several collaborating teams. Inside the phantoms, there were approximately 1400 measurement positions arranged in a 3 cm grid containing, $^{6}LiF:Mg,Ti/^{7}LiF:Mg,Ti$ TLDs (about 5500 pcs in each phantom). Additionally, at the surface of phantoms there were distributed several detector packages with the detector sets similar to that used in the DOSIS 3D project.

## 4.3 Other experiments and measurements

The ISS has hosted several biological experiments, which were accompanied by luminescent dosimeters that monitored local doses. In 2003 and 2004, the ESA MESSAGE-2 and MOBILIZATION experiments, which aimed to study bacterial activity in space, were carried out (Goossens et al., 2006). The list of the used TL detectors includes $^{7}LiF:Mg,Ti$, $^{7}LiF:Mg,Cu,P$ and $Al_2O_3:C$. Additionally, $Al_2O_3:C$ single crystals were used as OSL detectors. This was probably the first application of OSLDs in dosimetry in space since the Soviet SrS:Eu,Sm (ILK) in the early 1960s. In a similar experiment BASE-A in 2006, eight TLD types were used: LiF:Mg,Ti ($^{nat}Li$, $^{7}Li$, $^{6}Li$), LiF:Mg,Cu,P ($^{nat}Li$, $^{7}Li$, $^{6}Li$), $Al_2O_3:C$, $CaSO_4:Dy$, as well as two versions of $Al_2O_3:C$ as OSLDs (single crystals and Luxel) (Vanhavere et al., 2008).

Over the years 2008 and 2009, the ESA astrobiology facility EXPOSE-E was attached to the external European Technology Exposure Facility (EuTEF) platform of the ISS Columbus module for 1.5 years (Berger et al., 2012). It housed a variety of organisms (from microorganisms to plant seeds) and organic chemical compounds. TL dosimetry was based on a variety of $^{7}LiF:Mg,Ti$ detectors provided by different research groups. The detectors located in the experimental trays in very close proximity to the biological samples measured doses exceeding 200 mGy. In another very similar experiment, a facility named EXPOSE-R was attached to the external side of the Russian Zvezda Module of the ISS for 682 days (over the years 2008-2011) (Berger et al., 2014), and the doses measured with $^{7}LiF:Mg,Ti$ TLDs exceeded 300 mGy (Fig. 10).

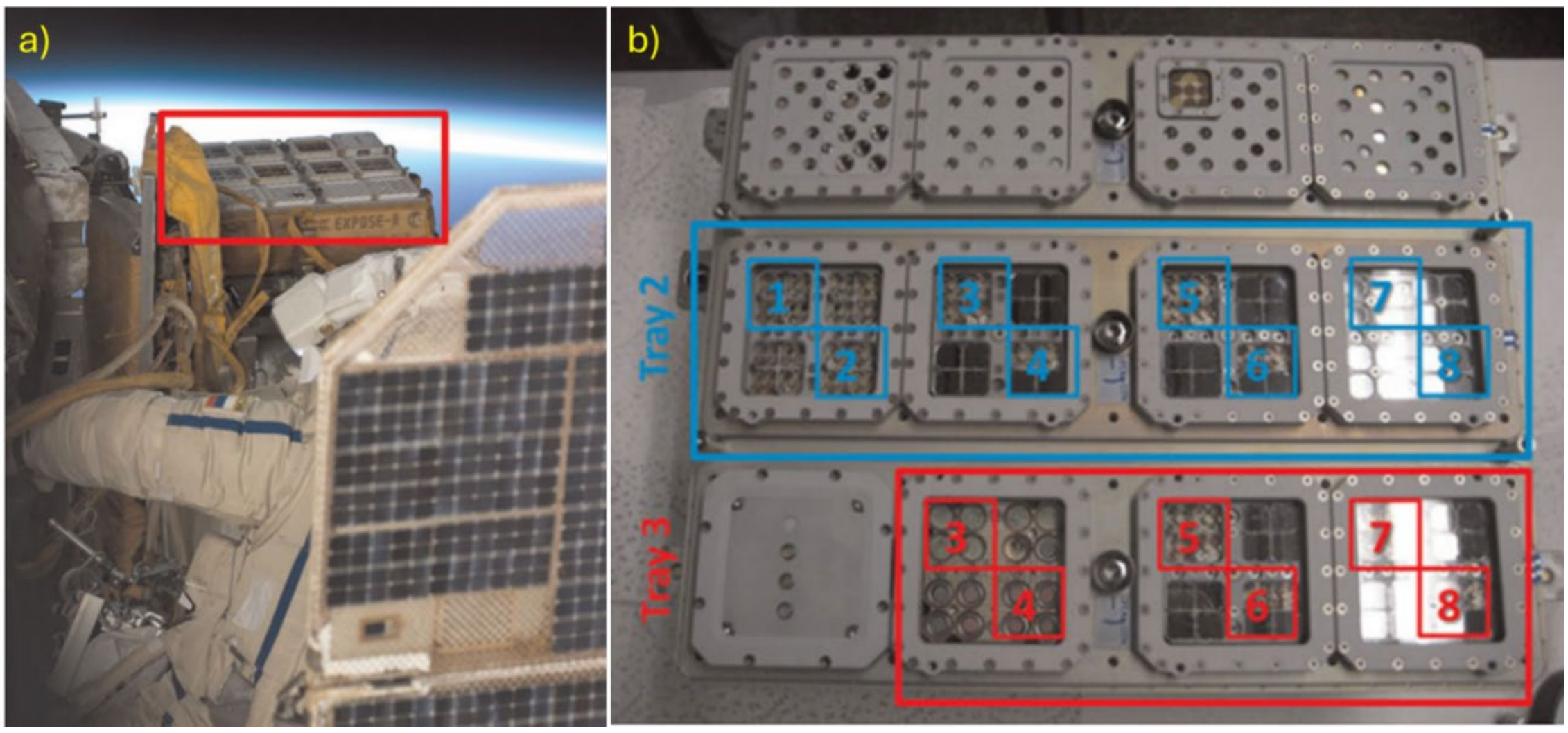

Fig. 10. EXPOSE-R experiment carrier (framed) attached to the outside of the Russian Zvzeda module a); Trays with biological samples and TLDs (b). Reproduced from (Berger et al., 2014).

The longest-lasting measurements conducted with passive detectors in space were probably those carried out as part of the JAXA “Stem Cells” project (Yoshida et al., 2022). For this experiment, frozen mouse embryonic stem cells were stored in the Minus Eighty Degree Laboratory Freezer for ISS (MELFI) on the ISS for 1584 days. The doses were measured using PADLES dosimetry packages attached to the sample box.

Besides the ISS, dose measurements were still performed for experiments on unmanned satellites. For instance, Zhou et al. (2018) used $^{7}LiF:Mg,Ti$/$^{6}LiF:Mg,Ti$ pairs in conjunction with track detectors on the Chinese satellite SJ-10 to measure the doses received by rice seeds and other biological samples. In another experiment, *Lithopanspermia*, which aimed to study the survival of lichens and bacteria, the samples were exposed to outer space conditions in a Biopan capsule mounted outside a Foton spacecraft (de la Torre et al., 2010). Stacks of $^{7}LiF:Mg,Ti$/$^{6}LiF:Mg,Ti$ were placed in the Biopan to measure the depth-dose profiles of cosmic radiation.

## 4.4 Relative luminescence efficiency to cosmic radiation

Since the 1960s, it has been known that the efficiency of TLDs for densely ionizing particles is different than that for gamma rays, normally used for calibration of detectors (Wingate et al., 1965). Since that time, there has been a gradual growth of knowledge on this subject; however, the number of investigations performed with high-energy ions, which are the most relevant to space applications, remained limited. As a turning point, may be considered the putting into operation in the mid-1990s of the heavy ion accelerator (HIMAC) at the National Institute of Radiological Sciences in Chiba (Japan), capable of accelerating ions up to xenon and to energies up to 800 MeV/nucleon (Kodaira et al., 2024). In 2002, the ICCHIBAN project (Intercomparison of Cosmic Rays with Heavy Ion Beams at NIRS) was started (Uchihori et al., 2002; Yasuda et al., 2006). In the following years, several ICCHIBAN runs brought together virtually all the research teams involved in space dosimetric measurements, resulting in the generation of a substantial amount of data. Following the completion of ICCHIBAN, research on radiation detectors at HIMAC has been, and continues to be, conducted within many individual projects.

The experiments at HIMAC, as well as at several other accelerator facilities, enabled the gathering of a considerable amount of data on the efficiency of detectors to energetic ion beams. With this collected data, it became possible to attempt to calculate the effective TL efficiency to cosmic radiation by folding the experimental efficiency values with the simulated cosmic radiation spectra. Such calculations were performed for the low Earth orbit conditions for LiF:Mg,Ti and LiF:Mg,Cu,P TLDs (Bilski et al., 2016), and for the lunar orbit conditions for LiF:Mg,Ti, LiF:Mg,Cu,P and $Al_2O_3:C$ OSLDs (Bilski et al., 2024b). The most important finding was that the relative efficiency may strongly depend on the shielding thickness – see Figures 11 and 12.

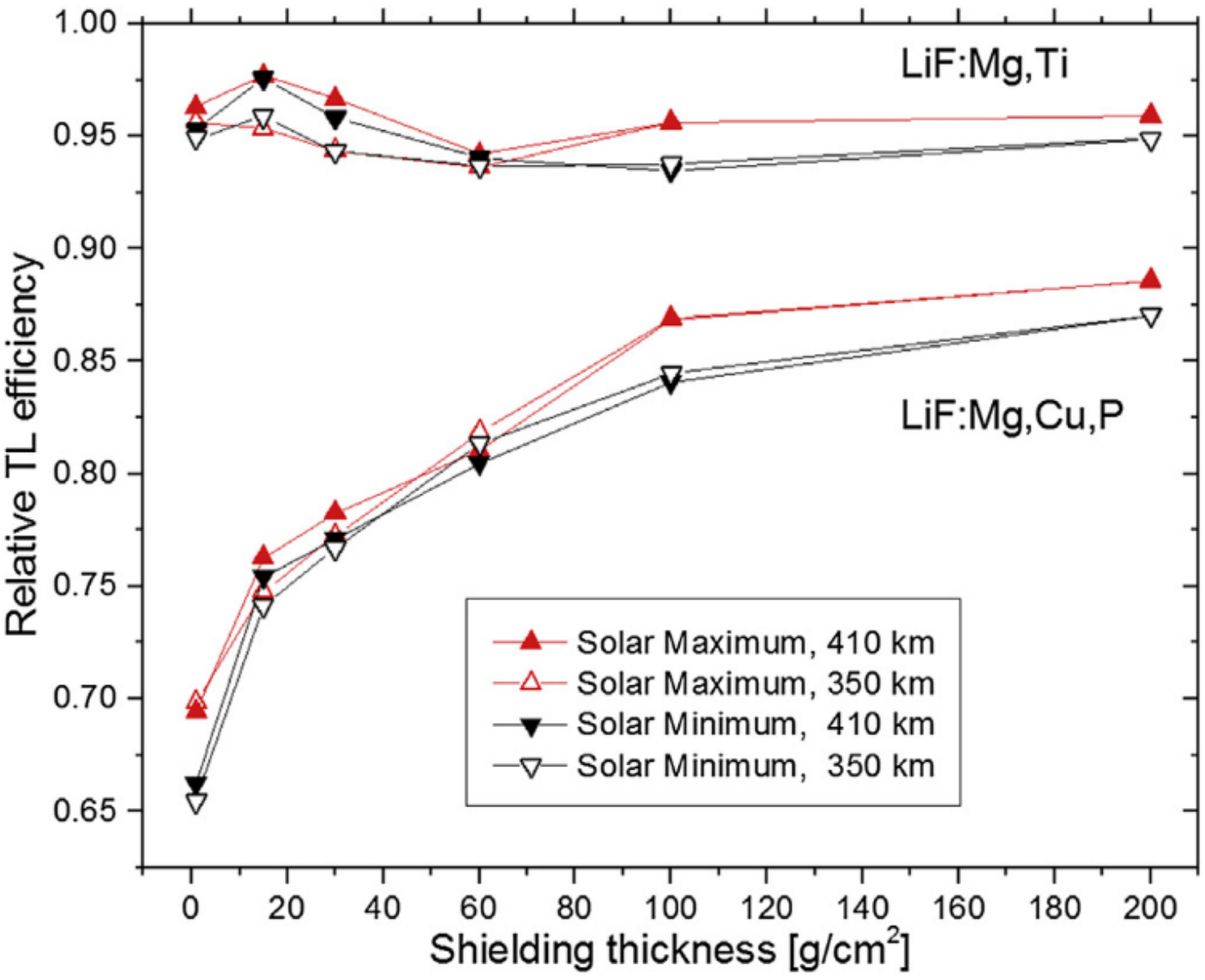

Fig. 11. Dependence of the relative TL efficiency for low Earth orbit cosmic radiation spectrum on Al shielding thickness. Reproduced from (Bilski et al., 2016).

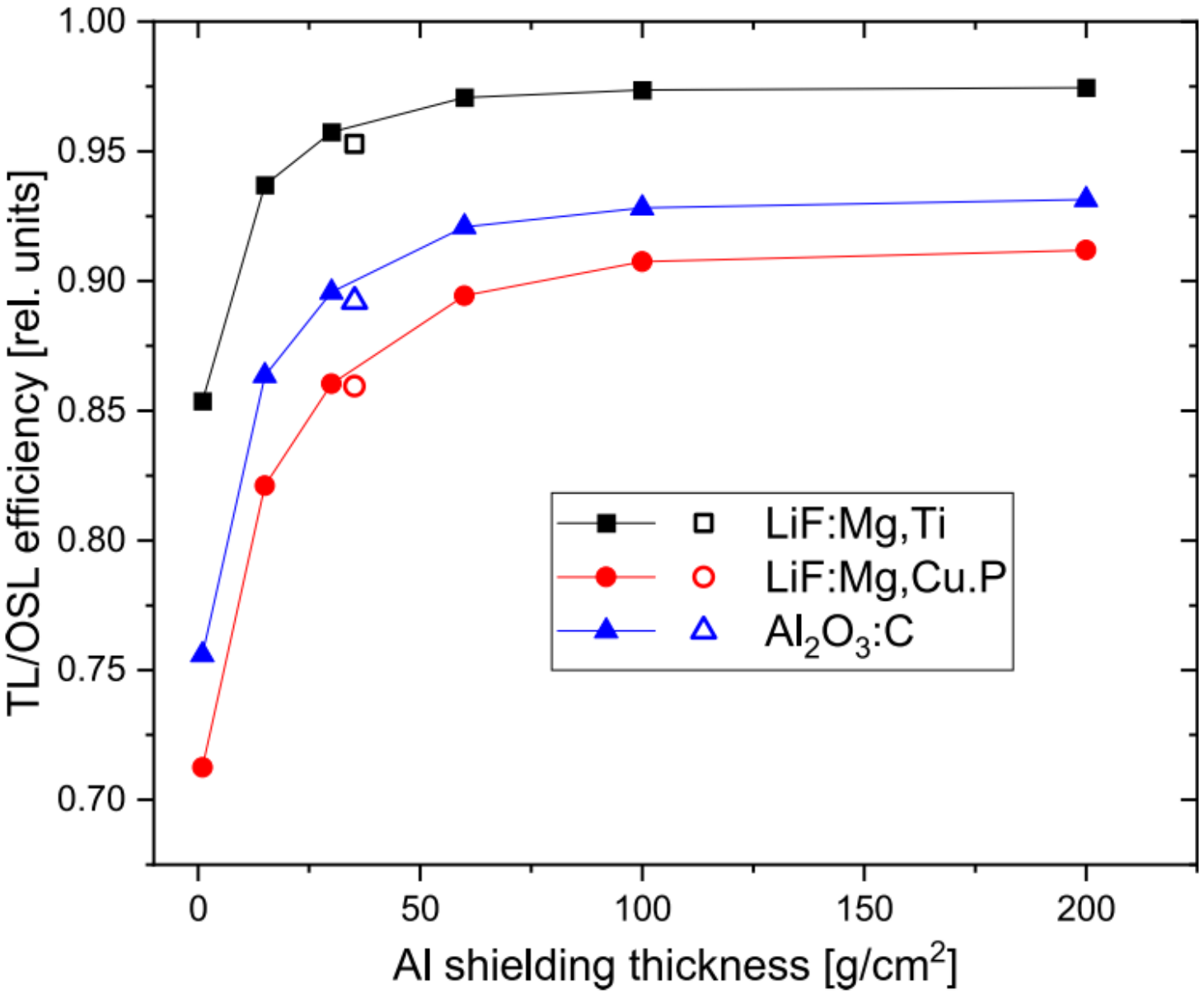

Fig. 12. Dependence of the relative TL/OSL efficiency for cis-lunar cosmic radiation spectrum on Al shielding thickness. Open symbols - efficiency calculated for the spectrum inside the ORION spacecraft shielding for Artemis I flight. Reproduced from (Bilski et al., 2024b).

### 4.5 Fluorescent nuclear track detectors.

The most recent development in the application of luminescent passive detectors in space dosimetry is Fluorescent Nuclear Track Detectors (FNTD). This entirely new type of radiation detector was developed by Akselrod and coworkers (Akselrod et al., 2003; Akselrod and Akselrod, 2006) at the beginning of the century. It was based on $Al_2O_3$ crystals doped with carbon and magnesium. The principle of the method consists of radiophotoluminescence emitted by color centers created by radiation on their path through a crystal, which is observed by a fluorescence microscope. FNTDs enable imaging of a particle track with sub-micrometer resolution, and the intensity of luminescence emitted from a track depends on LET. The potential of $Al_2O_3$ FNTDs for application in dosimetry of cosmic radiation has been recognized very early (Akselrod et al., 2006; Sykora et al., 2008), however, there is so far no published report on their actual use in space.

About ten years after the emergence of $Al_2O_3$:C,Mg, another type of FNTD detector was developed: undoped LiF single crystals (Bilski and Marczewska, 2017). Similarly to $Al_2O_3$, LiF enables imaging of tracks of various particles, and track intensity depends on the particle LET (Bilski et al., 2019; Bilski et al., 2024a). LiF FNTDs have been flown on the ISS already since 2017 (within DOSIS 3D passive detector packages) (Bilski, 2019), but for a long time no method was available for reconstructing the LET spectrum of the complex cosmic radiation field, in a similar manner as it is done with plastic nuclear track detectors. In 2022, LiF crystals were used within the MARE experiment in the lunar orbit (Artemis I mission). For the analysis of the MARE results, a method of extracting LET data from track images was developed, and LET fluence spectra were successfully reconstructed (Bilski et al., 2026).

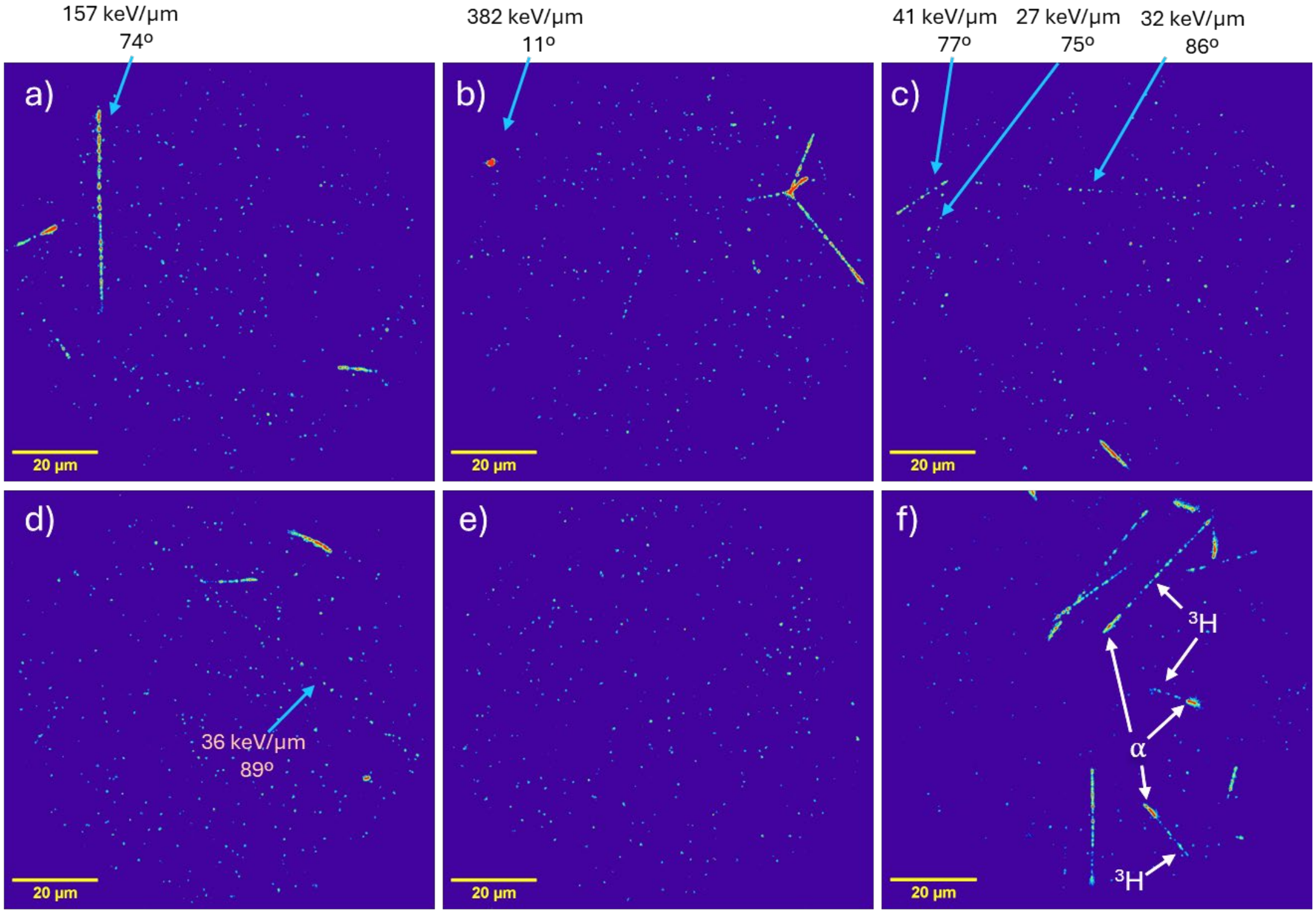

Fig. 13. Examples of typical fluorescent track images registered with LiF FNTDs within the MARE experiment at the lunar orbit (Artemis I mission). Panels a) to e) represent $^7LiF$ detectors, while panel f) $^{nat}LiF$. For the selected tracks the obtained values of LET in water and angle of incidence are given. The color scale is arbitrary. Reproduced from (Bilski et al., 2026).

## 5. Summary

The application of luminescent dosimeters in space extends over the entire period of more than six decades of space exploration. It began — somewhat surprisingly — not with a TL, but with an OSL dosimeter (SrS:Eu.Sm) in 1960. In later years, TLDs dominated passive space dosimetry, with LiF:Mg,Ti detectors being the most widely used, as is also the case in other dosimetry applications. The most common TLD configuration is a pair of $^7LiF$:Mg,Ti/$^6LiF$:Mg,Ti detectors, used in conjunction with plastic nuclear track detectors. Other TL materials important for space dosimetry are $CaSO_4$:Dy, used in the Pille system, and $Mg_2SiO_4$:Tb utilized in the Padles system of Japanese operational dosimetry.

It may be expected that active systems, capable of providing results in real time, will gradually replace luminescent dosimeters, along with other passive systems, in some space applications. This applies in particular to operational dosimetry — such a transition already took place for NASA dosimetry. However, it seems that they will remain the detectors of choice for certain space applications, such as dose monitoring for biological experiments or phantom measurements, thanks to their advantageous features: small size, high reliability and robustness, and the ability to be used unattended over extremely long measurement periods (up to several years).

## Acknowledgements

This work was funded by the National Science Centre, Poland (Grant No 2020/39/B/ST9/00459).

## Appendix

Table A1. List of luminescent detector types used in space dosimetric measurements.

| | Detector type | The earliest known use in space | References | Remarks |
|---|---|---|---|---|
| TL | $Al_2O_3$:C | 1994 STS-60 | (Badhwar et al., 1996) | |
| | alumino-phosphate glass | 1961 Vostok-2 | (Volynkin et al., 1966) | Soviet crew dosimeters |
| | BeO:Na | 1998 STS-91 | (Badhwar et al., 2002) | |
| | $CaF_2$:Dy | 1991 Mir | (Vana et al., 1992) | |
| | $CaF_2$:Mn | 1961 satellites[*] | (Attix et al., 1963) | |
| | $CaF_2$:Tm | 2000 ISS | (Gaza et al., 2007) | |
| | $CaSO_4$:Dy | 1979 Salyut-6 | (Akatov et al., 1981) | |
| | $CaSO_4$:Tm | 1979 Salyut-6 | (Akatov et al., 1981) | |
| | $^{nat}LiF$:Mg,Ti | 1962 Mercury-8 | (Warren and Gill, 1964) | |
| | $^{6}LiF$:Mg,Ti | 1965 Gemini-4 | (Stovall et al., 1968) | |
| | $^{7}LiF$:Mg,Ti | 1965 Gemini-4 | (Stovall et al., 1968) | |
| | $^{nat}LiF$:Mg,Cu,P | 1987 satellites[*] | (Zhong-lun et al., 1993) | |
| | $^{6}LiF$:Mg,Cu,P | 2001 ISS | (Reitz et al., 2005) | |
| | $^{7}LiF$:Mg,Cu,P | 2001 ISS | (Reitz et al., 2005) | |
| | $Mg_2SiO_4$:Tb | 1992 STS-47 | (Doke et al., 1995) | Japanese crew dosimeters |
| OSL | $Al_2O_3$:C | 2003 ISS | (Goossens et al., 2006) | |
| | BeO | 2017 ISS | (Bilski, 2026) | |
| | SrS:Eu,Sm (ILK) | 1960 Korabl-Sputnik 2 | (Janni, 1969) | also used in Gagarin flight (1961 Vostok-1) |
| RPL | Ag doped phosphate glass | 1965 Gemini-4[**] | (Stovall et al., 1968) | Toshiba glass |
| | LiF crystals | 2017 ISS | (Bilski, 2019) | used as FNTD |

(*) – unspecified, unmanned recoverable satellites.

(**) – RPL glass detectors were flown on satellites in 1961, but no dose was measured (Attix et al., 1963).